\documentclass[10pt, conference]{IEEEtran}
\IEEEoverridecommandlockouts
\usepackage[numbers, sort&compress]{natbib}
\usepackage{amsmath, amssymb, amsthm, amsfonts}
\usepackage{mathtools}
\usepackage{booktabs}
\usepackage{graphicx}
\usepackage{siunitx,amsmath}
\usepackage{array}
\usepackage{float}
\usepackage{algorithm}
\usepackage{algpseudocode}
\usepackage{ragged2e}
\usepackage{tikz}
\usepackage{subcaption}
\usepackage{dblfloatfix}
\usepackage{titlesec}
\usepackage{multirow}
\usepackage{booktabs}
\usepackage{subcaption}  
\usepackage{subfig}

\titlespacing*{\section} {0pt}{1.5ex}{1ex}
\titlespacing*{\subsection} {0pt}{1ex}{1ex}

\AtBeginDocument{%
    \setlength\intextsep{3pt}%
    \setlength\textfloatsep{5pt}}
\begin{document}



\title{A Digital-Twin Framework for Resilient LEO Beam Pointing Under Control-Link Degradation} 

\author{\IEEEauthorblockN{
Mohammad Sajid Shahriar\IEEEauthorrefmark{1},
Sambrama Hegde\IEEEauthorrefmark{1}, and Shih-Chun Lin\IEEEauthorrefmark{1}
}\vspace{0.5em}
\IEEEauthorblockA{\IEEEauthorrefmark{1} Intelligent Wireless Networking (iWN) Laboratory, Department of Electrical and Computer Engineering, \\
North Carolina State University, NC, USA. Email: \texttt{\{mshahri, sambram, slin23\}@ncsu.edu}\\
}
}

\maketitle
\begin{abstract}
Low Earth Orbit (LEO) satellites rely on electronically steered phased arrays that must continuously point towards a ground station, which requires the Angle of Departure (AoD) to be recomputed at every step and delivered periodically over a dedicated control channel. When the control link degrades through jittery or lost updates, the AoD estimate becomes stale, pointing accuracy deteriorates, and the link loses gain. Accordingly, we formulate LEO beam pointing under a degrading control link as a state-estimation resilience problem and propose a digital twin (DT) framework that decouples state acquisition from the deterministic beam-control pipeline. The framework maintains a predicted AoD estimate, so that the beamformer is agnostic to whether its input arrives from measurement or prediction. We examine two disruption regimes, prolonged outage and jittery updates, and implement the framework with five estimators: a Kalman filter (KF), scheduled batch least-squares (Batch-LS), innovation-triggered least-squares (Trigger-LS), a black-box GRU, and the hybrid KalmanNet. Evaluated in closed loop with Systems Tool Kit (STK) on real satellite data, the results show that no single estimator dominates across regimes. The GRU, having learned the orbital motion, extends the tolerable outage gap from $\textbf{28}$ s to $\textbf{30}$ s or the model-based methods to roughly $\textbf{50}$ s under the $\textbf{1}^\circ$ threshold, whereas the smoothing filters reject timing jitter best, with the KF attaining the lowest RMSE. In the RF link, the GRU holds the transmitter gain loss within $\textbf{0.05}$ dB (mean) of ideal pointing during a $\textbf{12.2}$ dB on average and up to $\textbf{57.5}$ dB.
\end{abstract}


\setlength{\abovecaptionskip}{3px}
\setlength{\belowcaptionskip}{-5px}

\section{Introduction}
Low Earth Orbit (LEO) satellite constellations have become a key part of next-generation networks, extending high-throughput, low-latency connectivity to remote and underserved areas for both commercial and military users \cite{leo1,leo2}. Compared with geostationary systems, LEO offers lower latency and faster deployment turnaround \cite{dyspan}. LEO satellites move quickly relative to a ground station, so the beam must continuously follow the overflight trajectory, which is why electronically steered phased arrays are widely used on both the satellite and terminal sides. Since the received power depends directly on how well the beam is pointed, even small control errors can degrade link capacity \cite{phasearray}. 

Beam control in LEO links is commonly derived from the satellite's ephemeris, used both to provide a 
coarse pointing direction ahead of fine-tracking correction \cite{drl}, and to steer spatial nulls away from satellites for interference mitigation \cite{spec_share}. 
In this work, beam control is expressed through the Angle of Departure (AoD), the azimuth-elevation pair between the satellite and ground station, which must be recomputed at every time step as the satellite's ephemeris. Its position and rate of change are delivered periodically over a dedicated control channel, distinct from user data delivery, as recognized in non- terrestrial network standardization efforts \cite{uplink}.


Beamforming-dependent LEO systems rely on control information that is distinct from the payload signal itself. The beam directions of a satellite can be flexibly controlled under the guidance of a beam management plan computed at the gateway or control station and delivered to the satellite \cite{zhu2024beam}. Similarly, satellite selection and beamforming commands can be computed centrally and proactively disseminated to the satellites through feeder links, following an epoch-level, gateway-centric control architecture \cite{wang2026joint}. Accordingly, the satellite does not determine its own beam pointing, and the AoD at each epoch is governed by the control information received over the ground-to-satellite control link. We therefore consider the case of control link degradation, in which the quality of this link deteriorates and the delivery of control information becomes unreliable or delayed. In this regime, the satellite’s transmit chain remains fully functional, yet it is progressively deprived of the fresh beam management and beamforming commands it needs to keep the AoD current. Hence, degradation of the control link alone is sufficient to hamper beam tracking, even though the downlink data path itself is never compromised.

Prior beam-tracking work generally assumes the control input arrives continuously and reliably, focusing instead on refining tracking accuracy under benign disturbances such as attitude estimation delay or RF-chain non-idealities \cite{drl}. A separate line of work has focused on the antenna array itself, discrete steering granularity \cite{phasearray}, movable-antenna geometries \cite{beam}, and swarm-based distributed arrays \cite{phase2}, to improve gain and pointing precision, but these designs assume the state driving the control decision is reliably available. Related work has also shown resilience against interference through diversity and adaptive combining on the receive path \cite{infocom, dyspan}, but not applied to this satellite beam-control setting. Data-driven, model-based resilience approaches have also been applied in other networked-systems contexts, such as software-defined vehicular networks \cite{sajid1}, though such approaches remain unexplored for LEO satellite state maintenance. To our knowledge, no prior work treats LEO beam-control degradation under selective uplink performance as a state-estimation resilience problem.

\begin{figure}[t]
    \centering
    \includegraphics[width=0.85\linewidth]{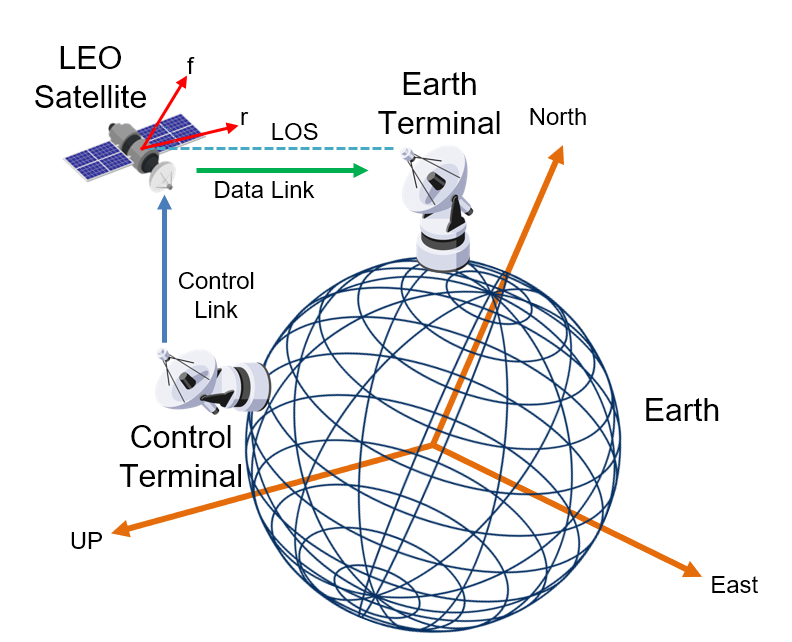}
    \caption{The scenario and geometry of LEO to GS downlink communication.}
    \label{fig:geometry}
\end{figure}

\begin{figure*}[h]
    \centering
    \includegraphics[width=0.9\linewidth]{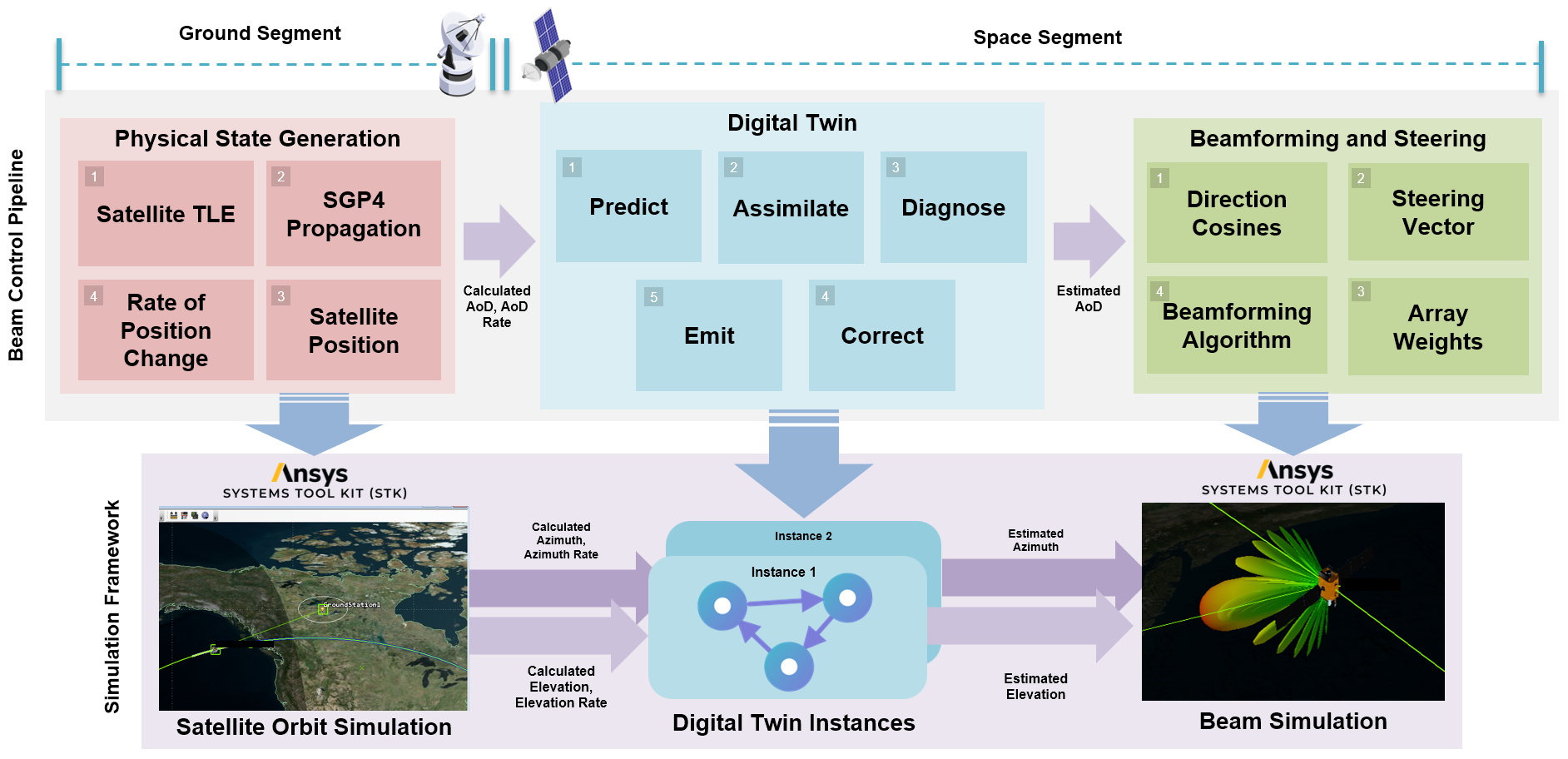}
    \caption{The beam-control pipeline within the DT framework.}
    \label{fig:framework}
\end{figure*}

In this paper, we propose a digital twin (DT) framework that sustains beam control when fresh control state data is delayed or unavailable. We formalize two uplink disruption scenarios, jittery updates, in which ephemeris samples arrive at irregular and unpredictable intervals, and prolonged outage, in which no update arrives for an extended interval. The proposed framework maintains an estimate of the AoD state, so the beam-control pipeline is agnostic to whether its input comes from measurement or prediction. We instantiate the framework with analytic and learned estimators. We evaluate the framework in closed loop with Systems Tool Kit (STK) as a physical-world surrogate, reporting AoD estimation error, antenna gain performance, and convergence time, 

The remainder of the paper is organized as follows. Section II presents the system model and problem definition. Section III describes the proposed DT framework for beam control. Section IV presents the simulation and results. Section V concludes the paper.
\section{System Model and Problem Definition}
\label{sec:problem}

We consider a downlink communication system with three components as illustrated in Fig.~\ref{fig:geometry}. A LEO satellite (ST), a receiver Earth terminal (ET), and a control terminal (CT), both fixed on the Earth's surface. The satellite carries a phased-array antenna capable of electronic beamforming and beamsteering, and it transmits user data to the ET over a downlink beam. As the satellite moves along its orbit, it must keep this beam pointed at the ET. The pointing information it needs for this is the AoD, which the CT computes and sends to the satellite periodically over a separate control link. The satellite steers its beam using only the received AoD which keeps the satellite simple and offloads the task of tracking the geometry to the ground.

We define the AoD as the pointing direction, relative to the satellite, along which the transmit beam must be steered to place its main lobe on the ET. Because the geometry between the ST and the ET changes quickly with orbital motion, the AoD also changes quickly and must be refreshed often. The AoD can be represented in more than one way. We define the simplest form as a single angle, which we refer to as the one-dimensional (1D) AoD. Whereas, a full description of the pointing direction uses an azimuth--elevation pair, referred to as the two-dimensional (2D) AoD. Fig.~\ref{fig:geometry} shows the geometry behind these angles, including the line-of-sight (LOS) vector from
the satellite to the ET and the satellite's forward heading direction $\hat{f}$. The precise definitions of the 1D and 2D AoD are discussed in the following section.

The calculated AoD and its rate of change are uplinked to the ST. The downlink beam that carries user data and the control link that carries the AoD occupy separate, widely spaced frequency bands. As a result, the control link can be degraded or lost without affecting the downlink data channel. In such a case, the satellite has a fully working transmit chain, but may starve of fresh AoD updates. Since the beam pointing depends entirely on how current the AoD is, degradation of the control link alone is enough to break beam tracking even when the downlink itself is healthy.

We assume such control-link impairment and study its effect through two representative cases that bound the range of practical impairments:
\begin{itemize}
    \item \textbf{Jittery updates:} AoD updates still arrive, but at irregular and unpredictable times with variable latency, so that consecutive updates are
    separated by a changing, non-deterministic gap. Each update is valid on its own, but it is time-stamped and already stale by an unknown amount when it is applied. 
    \item \textbf{Prolonged outage:} The control link is lost for an extended interval, so that no AoD update is received for a duration that may cover a significant part of the pass. During this interval the satellite must keep its beam pointed with no external correction, relying only on the AoD predicted from the last valid update. 
\end{itemize}

In both cases the beamforming and beamsteering formulation is unchanged. The only degradation is the timeliness of the AoD fed into it.

\section{Proposed DT Framework for Beam-Control}
\label{sec:solution}

The beam control pipeline is divided into two segments as shown in Fig.~\ref{fig:framework}. A ground segment hosted at the CT and a space segment hosted onboard the ST. The ground segment generates the pointing information and the space segment consumes it. On the ground, the CT keeps the ST and ET states, computes the AoD and its rate from them, and uplinks the result to the ST over the control link.  Onboard, the space segment holds the proposed DT framework and the beamforming--steering module. The DT maintains an internal estimate of the AoD state and feeds it to the module, so that the beam always has a valid pointing input whether or not a fresh AoD has just arrived.

\subsection{Ground Segment: AoD Calculation at the CT}
\label{sec:ground-segment}

As shown in Fig.~\ref{fig:framework}, the CT collects the data needed to track the link, such as the ST position and the ET position, and maintains the ST and ET states. In this work, we consider satellite two line element (TLE) and SGP4 based propagation for ST state generation. The ST state is expressed in geodetic coordinates as latitude ($\phi_{st}$), longitude ($\lambda_{st}$), and altitude ($h_{st}$), together with their rates of change $(\dot{\phi}_{st}, \dot{\lambda}_{st}, \dot{h}_{st})$. The ET state is given by its latitude ($\phi_{et}$), longitude ($\lambda_{et}$), and altitude ($h_{et}$). The AoD is obtained by expressing the ST in an ET centered East North Up (ENU) frame and projecting the LOS onto the ST forward--right basis. The geodetic offsets $\Delta\phi_{deg}, \Delta\lambda_{deg}$ are scaled by the local meters per degree factors $M_\phi, M_\lambda$ to give the ENU LOS vector $\vec{l}_{los}=[E,N,U]^{T}$ and its unit form $\hat{u}_{los}=\vec{l}_{los}/\lVert\vec{l}_{los}\rVert$. The heading basis $\hat{f}$ is recovered from the finite difference velocity and paired with the orthogonal right-basis vector $\hat{r}$ to complete the ST local forward--right frame, with $f=\hat{u}_{los}\!\cdot\!\hat{f}$ and $r=\hat{u}_{los}\!\cdot\!\hat{r}$. The proposed DT framework is scalable in terms of antenna array. So, the pointing direction can be either one-dimensional or two-dimensional. To feed this framework, the CT determines 1D AoD with only a single off-boresight angle,
\begin{equation}
\theta=\arccos\!\big(\hat{u}_{los}\!\cdot\!\hat{b}\big),
\label{eq:aod1d}
\end{equation}
where $\hat{b}$ is the ST antenna boresight reference. Whereas, the 2D AoD resolves the full direction as an azimuth--elevation pair,
\begin{equation}
Az=\operatorname{atan2}(r,f),\qquad
El=\operatorname{atan2}\!\big(U,\sqrt{E^{2}+N^{2}}\big).
\label{eq:azel}
\end{equation}
We write the AoD generically as a $d$-dimensional vector of angles,
\begin{equation}
\mathbf{a}=
\begin{cases}
\theta, & d=1 \quad(\text{1D}),\\[2pt]
[\,Az,\ El\,]^{T}, & d=2 \quad(\text{2D}),
\end{cases}
\label{eq:aod-generic}
\end{equation}
so that the 2D form fixes the direction completely while the 1D form keeps only the boresight separation, which is sufficient where a single steering axis is used. In both cases the CT uplinks $\mathbf{a}$ together with its rate $\dot{\mathbf{a}}$ as the measurement $z_k$ consumed by the space segment.

\subsection{Space Segment: Digital Twin and Beamforming}
\label{sec:space-segment}

The space segment runs onboard the ST and turns the received AoD into array weights while protecting the beam from gaps in the uplink. It has two parts: a fixed beamforming and steering module that converts an AoD into the array excitation, and the DT that supplies the AoD the module consumes. The ST forms and steers its beam by driving a uniform array with weights $\mathbf{w}$ derived from the AoD $\mathbf{a}$. The module extracts the AoD $\mathbf{a}$ using~\eqref{eq:aod-generic} from the maintained AoD state $\hat{\mathbf{x}}$, maps $\mathbf{a}$ to the directional cosines $\mathbf{u}_0$, and maps those to the array weights $\mathbf{w}$. When the weight map accepts an AoD of 1D angle, it steers along a single axis (one directional cosine), while the 2D pair steers in both (two). It is otherwise identical, and everything upstream of it is written in terms of the generic $\mathbf{a}$, so either the 1D or the 2D AoD can be plugged in without changing the pipeline or the DT. The
value of $\hat{\mathbf{x}}$ is supplied by the DT, and the mapping does not depend on whether $\hat{\mathbf{x}}$ came from a measurement or from prediction. We propose a DT that decouples the acquisition of physical state from the pipeline. It maintains an internal estimate of the AoD state and feeds it to the same weight-generation pipeline, so that beam control keeps receiving valid inputs whether or not fresh measurements arrive.

\subsubsection{DT Abstraction}

The DT maintains a persistent state $\mathcal{S}$ advanced once per step $k$
by an ordered sequence of five operators. Each step carries a measurement $z_k$ and an availability flag $a_k\in\{0,1\}$. The operators
$\mathcal{P},\mathcal{U},\mathcal{D},\mathcal{C}$ may be analytic or learned,
and the diagnose and correct stages are used only by the variants that
recalibrate:
\begin{itemize}
\item \textbf{Predict:} Propagate the state forward,
$\hat{\mathbf{x}}^-_k=\mathcal{P}(\hat{\mathbf{x}}_{k-1},\Delta t_k)$, so that a
pointing estimate is always available to the beamforming module at the
moment it is queried. For the three model-based variants, $\mathcal{P}$ runs at
a fast internal rate decoupled from uplink arrivals. Whereas for the black-box variant, it is a single learned step.
\item \textbf{Assimilate:} When a validated sample is available ($a_k=1$),
correct the propagated state against it,
$\hat{\mathbf{x}}_k=\mathcal{U}(\hat{\mathbf{x}}^-_k,\tilde{z}_k)$, where
$\tilde{z}_k$ is the validated measurement and $\mathcal{U}$ is an analytic gain
(KF, Batch-LS, Trigger-LS) or a learned gain (KalmanNet). Otherwise ($a_k=0$),
the step is predict only, $\hat{\mathbf{x}}_k=\hat{\mathbf{x}}^-_k$. The black-box variant
instead carries the last sample forward and continues its learned extrapolation
across the gap.
\item \textbf{Diagnose (optional):} For variants that recalibrate, compute a
self-health signal $g_k=\mathcal{D}(\mathcal{S}_k)$ from the recent history of
the state (e.g., innovation variance, time since last correction).
\item \textbf{Correct (optional):} If a policy $\pi(g_k)$ fires, apply a
further adjustment against a buffered window of past measurements.
\item \textbf{Emit:} Output the resulting estimate into the pipeline and store
it for the next step.
\end{itemize}

\subsubsection{DT State}
\label{sec:state-model}

The DT estimates the AoD state by tracking each AoD component. An AoD
component consists of the angle, its rate, and a measurement bias. Stacked over
the $d$ components, the state is
\begin{equation}
\mathbf{x}=\big[\,\mathbf{a}^{T},\ \dot{\mathbf{a}}^{T},\ \mathbf{b}^{T}\,\big]^{T}
\in\mathbb{R}^{3d},
\label{eq:cpsstate}
\end{equation}
where $\mathbf{a}$ denotes the angles, $\dot{\mathbf{a}}$ their rates,
$\mathbf{b}$ the per-component biases, and $d\in\{1,2\}$. For $d=1$, this
reduces to the triplet $[\,\mathrm{aod},\ \dot{\mathrm{aod}},\ b\,]^{T}$. For
$d=2$, it stacks one such triplet per angle. This is the state of the three
model-based variants. The learned-gain variant (KalmanNet) drops the bias and
estimates $[\,\mathbf{a}^{T},\ \dot{\mathbf{a}}^{T}\,]^{T}\in\mathbb{R}^{2d}$, and the black-box variant carries no explicit state of this form,
replacing it with a recurrent hidden state.

\subsubsection{DT Variant Designs}
\label{sec:variants}

This section describes the DT variants where, first three variants share a analytical model based on a Kalman filter core. They differ only in whether, and when, an additional recalibration step is applied on top of this core. The two remaining variants replace part of the core with a learned component. The KalmanNet replaces the Kalman gain only, and the
gated recurrent unit (GRU) replaces the entire predict--assimilate loop.

\textbf{KF:} The KF relies only on the predict--assimilate above and bridges gaps in the uplink by continuing to predict. The corrector is disabled in this method. Here $F$ and $H$ denote the constant-velocity transition matrix and the observation matrix of the model-based state in \eqref{eq:cpsstate}.

\textbf{Scheduled batch least squares (Batch-LS):}
Let the buffer $\mathcal{H}_k$ hold the KF angle estimates
$\hat{x}_{\mathrm{aod},i}$ and the measured angles $\tilde{z}_{\mathrm{aod},i}$
at times $t_i$, for $i=1,\dots,n$. The corrector fits the linear residual model
$r(t)=\beta_0+\beta_1(t-t_1)$ to the discrepancy in the least-squares sense,
\begin{equation}
\hat{\boldsymbol{\beta}}=\mathbf{A}^{\dagger}
\big(\hat{\mathbf{x}}_{\mathrm{aod}}-\tilde{\mathbf{z}}_{\mathrm{aod}}\big),
\qquad \mathbf{A}=[\mathbf{1},\ \mathbf{t}-t_1],
\end{equation}
where $\hat{\boldsymbol{\beta}}=[\hat\beta_0,\hat\beta_1]^{T}$, $\mathbf{1}$ is
the all-ones vector, $\mathbf{t}=[t_1,\dots,t_n]^{T}$, $\dagger$ denotes the
pseudoinverse, and $\hat{\mathbf{x}}_{\mathrm{aod}}$,
$\tilde{\mathbf{z}}_{\mathrm{aod}}$ stack the buffered estimates and
measurements. The corrector then removes the predicted residual
$\hat r(t)=\hat\beta_0+\hat\beta_1(t-t_1)$ from the state and resets the bias
estimate,
\begin{equation}
\hat{x}_{\mathrm{aod},k}\leftarrow\hat{x}_{\mathrm{aod},k}-\hat r(t_k),\qquad
\hat b_k\leftarrow 0 .
\end{equation}
The corrector is executed every $T_{\mathrm{ls}}$, or sooner if the mean absolute residual over the last $60$ samples exceeds a threshold.

\textbf{Innovation-triggered LS (Trigger-LS):}
Trigger-LS uses the same corrector as Batch-LS, but its policy is
condition-driven. The corrector fires when the variance of the last $N$ angle innovations exceeds a threshold $\tau$,
\begin{equation}
\mathrm{Var}\{\nu_{k-N+1},\dots,\nu_k\}>\tau,
\end{equation}
where $\nu_k=\tilde{z}_k-H\hat{\mathbf{x}}^-_k$ is the innovation. The buffer is
cleared after each trigger.

\textbf{Learned Kalman gain (KalmanNet):}
KalmanNet is a hybrid adopted from the work in \cite{revach2022kalmannet}. It keeps the model-based predict step but replaces the analytic Kalman gain with a learned one, and therefore needs no process or measurement noise model. The state drops the bias term, $\mathbf{x}=[\,\mathbf{a}^{T},\ \dot{\mathbf{a}}^{T}\,]^{T}$, and the
constant-velocity prediction $\hat{\mathbf{x}}^-_k=F\hat{\mathbf{x}}_{k-1}$ is
retained, with $F$ and $H$ restricted to the bias-free state. A gated recurrent
unit produces the gain from the live innovation statistics,
\begin{equation}
K_k=g_\phi\big(\nu_k,\ \Delta z_k,\ \Delta\hat{\mathbf{x}}_k,\ h_{k-1}\big),
\qquad
\hat{\mathbf{x}}_k=\hat{\mathbf{x}}^-_k+K_k\,\nu_k,
\end{equation}
with innovation $\nu_k$ as defined above and recurrent memory $h_k$ replacing the
covariance that the analytic filter would propagate. 

\textbf{Learned estimator (GRU):}
The GRU is a black box recurrent network that replaces the entire
predict-assimilate loop. It carries no explicit state $\mathbf{x}$ and its memory
is a gated-recurrent hidden state. At each step, it receives the most recent
validated sample carried forward, the availability flag $a_k$, and the time since
that sample, and outputs a correction to the held angle and rate,
\begin{equation}
\hat{\mathbf{a}}_k=\bar{\mathbf{a}}_k+\delta_\psi\big(\bar{\mathbf{a}}_k,\ a_k,\
\Delta t^{\mathrm{obs}}_k,\ h_{k-1}\big),
\end{equation}
where $\bar{\mathbf{a}}_k$ is the held sample. Trained offline on passes from
other satellites, the GRU learns the motion itself rather than assuming constant
velocity, so during a gap it extrapolates the curved arc instead of coasting on a
straight line.

\begin{figure*}
\centering
  \begin{subfigure}[b]{0.48\linewidth}
    \centering
    \includegraphics[width=\linewidth]{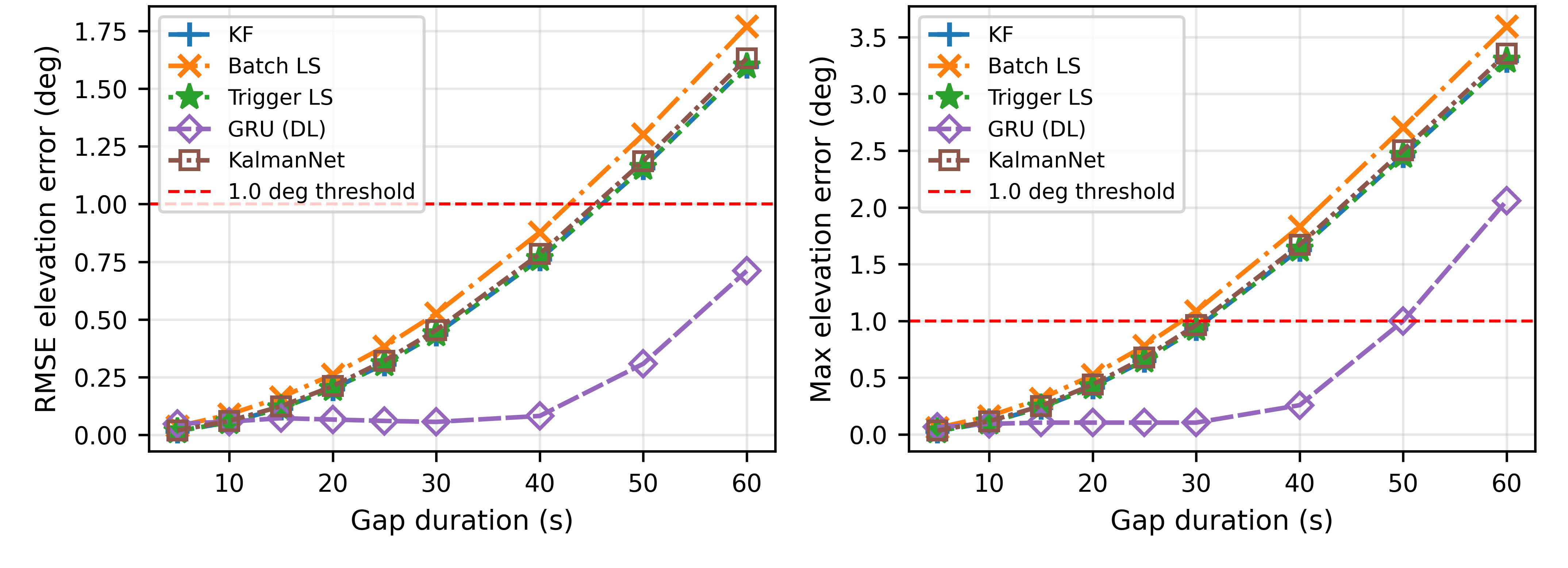}
    \caption{}
    \label{fig:missing_error_rmse}
  \end{subfigure}
  \hfill
  \begin{subfigure}[b]{0.48\linewidth}
    \centering
    \includegraphics[width=\linewidth]{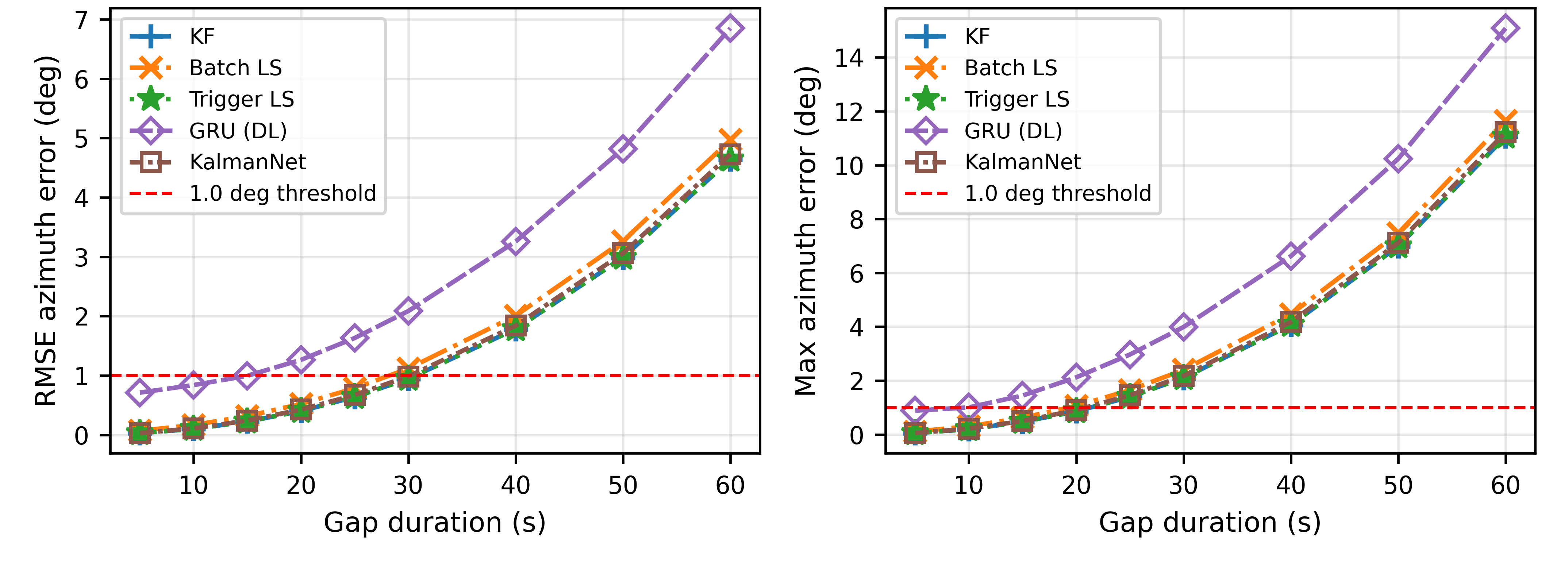}
    \caption{}
    \label{fig:missing_error_max}
  \end{subfigure}
  \caption{AoD error during a measurement outage vs.\ gap duration: (a) 1D (elevation) RMSE (left) and maximum error (right), (b) 2D (azimuth) RMSE (left) and maximum error (right).}
  \label{fig:missing_error}
\end{figure*}

\begin{figure*}
  \centering
  \begin{subfigure}[b]{0.48\linewidth}
    \centering
    \includegraphics[width=\linewidth]{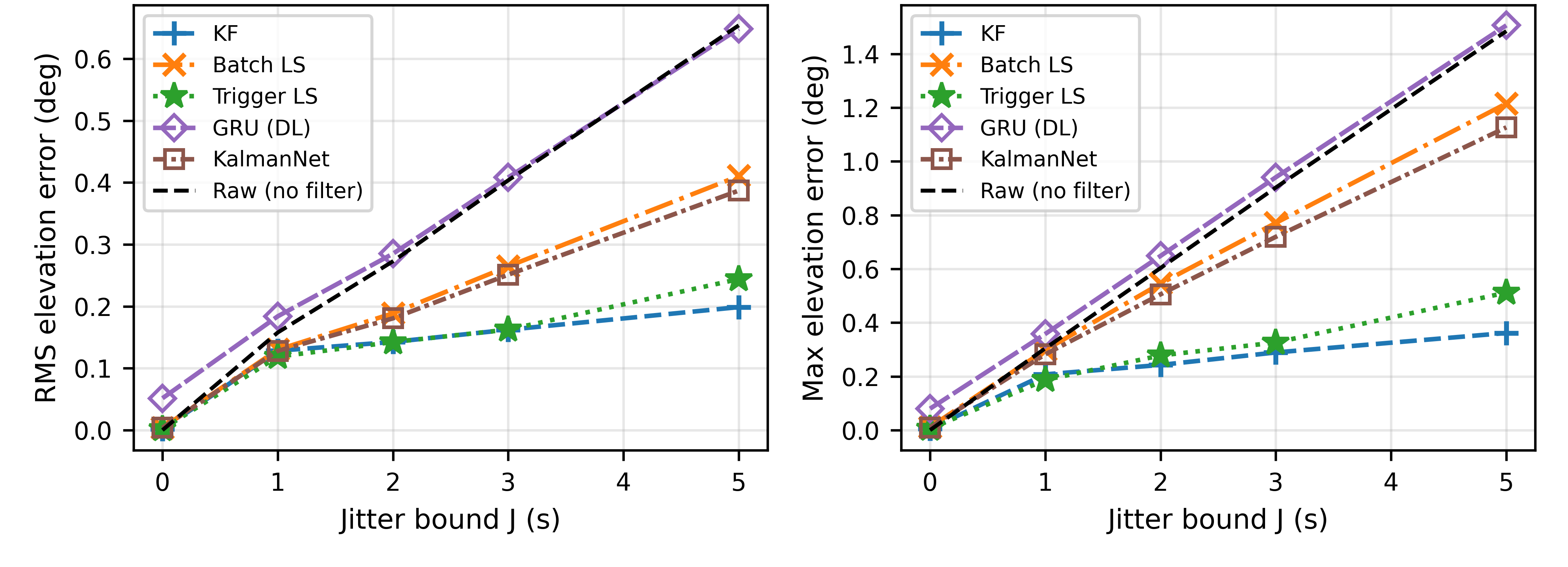}
    \caption{}
    \label{fig:jitter_error_el}
  \end{subfigure}
  \hfill
  \begin{subfigure}[b]{0.48\linewidth}
    \centering
    \includegraphics[width=\linewidth]{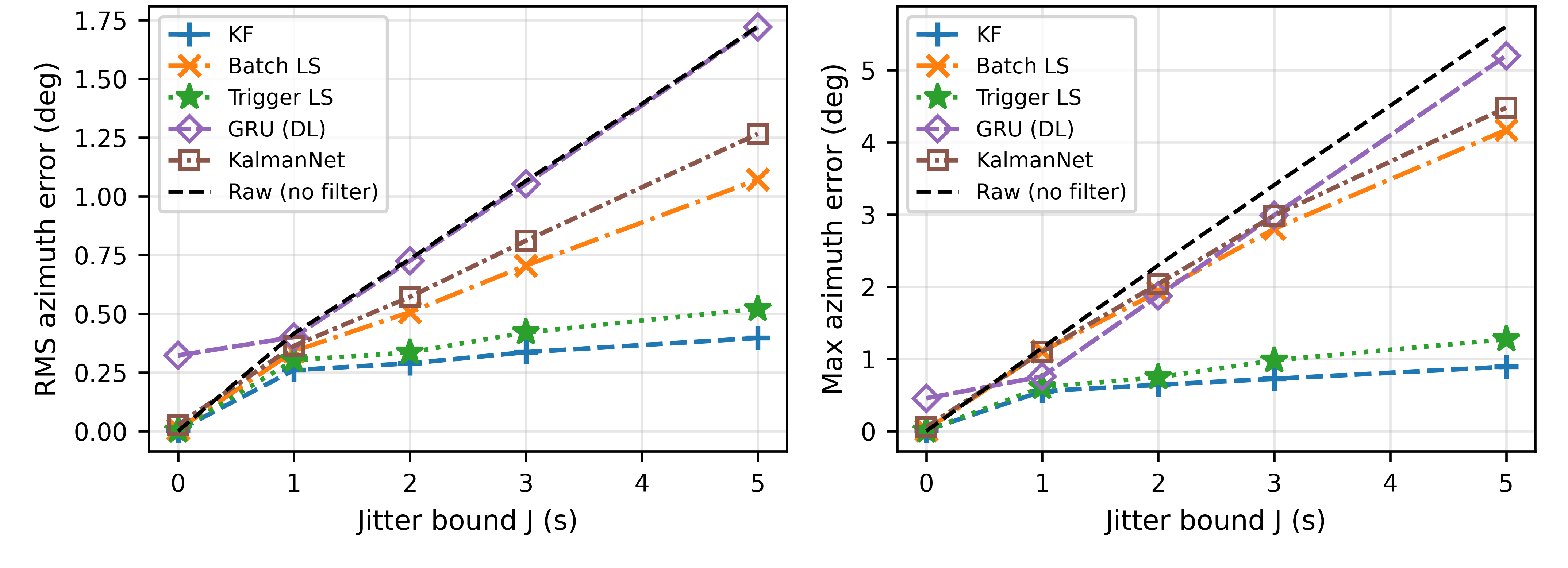}
    \caption{}
    \label{fig:jitter_error_az}
  \end{subfigure}
  \caption{AoD error under jittery updates vs.\ jitter bound $J$: (a) 1D (elevation) RMSE (left) and maximum error (right), (b) 2D (azimuth) RMSE (left) and maximum error (right).}
  \label{fig:jitter_error}
\end{figure*}

\begin{figure}[t]
  \centering
  \includegraphics[width=\linewidth]{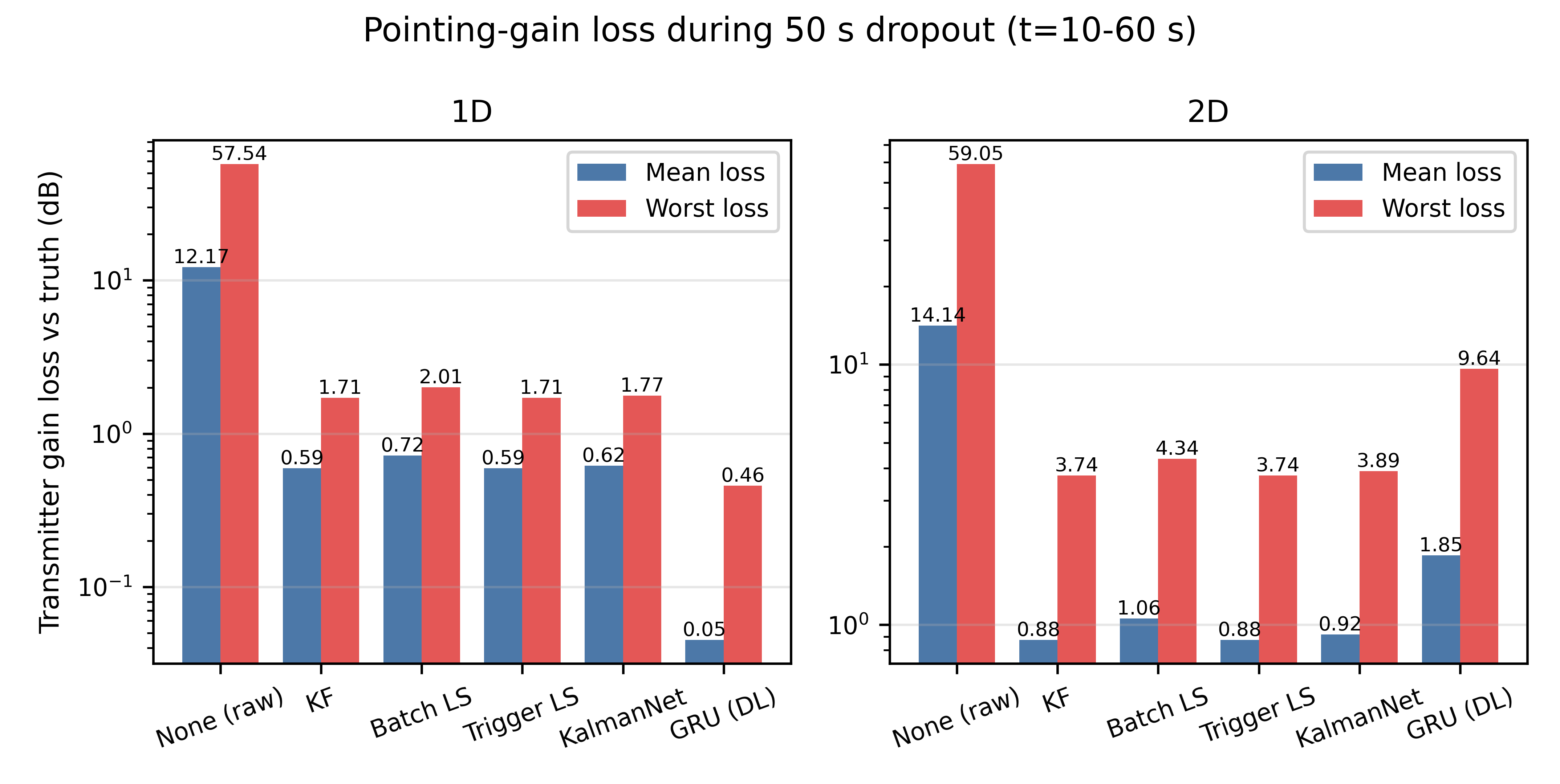}
  \caption{Pointing gain loss during outage for 1D (left) and 2D (right) AoD cases.}
  \label{fig:lb_missing}
\end{figure}

\section{Simulation and Results}
\label{sec:results}



In this section, we evaluate DT variants on a real satellite data based on TLE and STK simulation. The simulation settings and parameters, including the learned-estimator training configuration, are listed in Table~\ref{tab:setup}. We first consider the convergence time, defined as the time each estimator requires to pull an initial pointing offset back within the threshold. Table~\ref{tab:exp2-convergence} reports this quantity for initial offsets of
\SIrange{1}{10}{\degree} for the 1D case. For small offsets ($\leq\!\SI{2}{\degree}$), all methods converge within two seconds, and GRU and KalmanNet do so by the first update. For large offsets, the plain KF fails to recover from either the \SI{5}{\degree} or the \SI{10}{\degree} offset, since its measurement-bias state absorbs the discrepancy and thereby locks the estimate away from the truth, whereas every other estimator successfully converges.

\begin{table}[t]
  \centering
  \caption{Simulation and training parameters.}
  \label{tab:setup}
  \begin{tabular}{l l}
    \toprule
    Parameter & Value \\
    \midrule
    \multicolumn{2}{l}{\textit{Simulation}}\\
    Time step                     & \SI{1}{\second} \\
    Convergence threshold         & \SI{1}{\degree} \\
    Outage (missing) window       & \SI{50}{\second} ($t=\SIrange{10}{60}{\second}$) \\
    Jitter bound $J$              & \SIrange{0}{5}{\second} \\
    Jitter Monte-Carlo seeds      & \num{30} \\
    \midrule
    \multicolumn{2}{l}{\textit{GRU / KalmanNet training}}\\
    Training passes (satellites)  & \num{100} (\num{7}) \\
    Held-out test satellite       & 63700 (\num{13} passes) \\
    Training window               & \num{160} samples \\
    Optimizer                     & Adam (lr \num{3e-3}, cosine) \\
    GRU size                      & 2 layers, \num{64} hidden (${\approx}38$k params) \\
    \bottomrule
  \end{tabular}
\end{table}

\begin{table}[t]
  \centering
  \caption{Convergence time to within the \SI{1}{\degree} threshold vs.\ initial 1D pointing offset, per method. ``---'' marks runs that did not converge; ``$<$1'' denotes convergence within the first update.}
  \label{tab:exp2-convergence}
  \setlength{\tabcolsep}{10pt}
  \sisetup{table-format=1.1}
  \resizebox{\columnwidth}{!}{%
  \begin{tabular}{S[table-format=2.1] S S S S S}
    \toprule
    {Offset} & \multicolumn{5}{c}{Convergence time (\si{\second})} \\
    \cmidrule(lr){2-6}
    {(\si{\degree})} & {KF} & {Batch} & {Trigger} & {KalmanNet} & {GRU} \\
    \midrule
    1.0  & 1.0   & 1.0 & 1.0 & {$<$1} & {$<$1} \\
    2.0  & 2.0   & 1.0 & 2.0 & 1.0 & 1.0 \\
    5.0  & {---} & 1.0 & 9.0 & 3.0 & 1.0 \\
    10.0 & {---} & 1.0 & 9.0 & 4.0 & 1.0 \\
    \bottomrule
  \end{tabular}}
\end{table}

We next examine the AoD error accumulated during a prolonged outage in Fig.~\ref{fig:missing_error}. On elevation, for short gaps e.g., $\leq\!\SI{10}{\second}$, all estimators remain within \SI{0.1}{\degree}. As the gap grows, the model-based methods drift away, reaching a peak error of about \SI{0.93}{\degree} (RMSE~$\approx\SI{0.44}{\degree}$) at a \SI{30}{\second} gap and \SIrange{2.4}{2.7}{\degree} at a \SI{50}{\second} gap, which limits their maximum tolerable gap under the \SI{1}{\degree} threshold to \SIrange{28}{30}{\second}. The GRU is the exception, as it holds the peak error to \SI{0.10}{\degree} at \SI{30}{\second} and \SI{1.0}{\degree} at \SI{50}{\second}, extending the tolerable gap to roughly \SI{50}{\second}. On azimuth, this advantage reverses, as the axis sweeps faster and over a far wider range. Here the GRU becomes the worst estimator as the RMSE becomes \SI{6.9}{\degree} at \SI{60}{\second}, exceeding the threshold within \SI{15}{\second}. Whereas, the model-based filters remain best (\SIrange{4.7}{5.0}{\degree}). 

We then evaluate robustness against jittery updates, where each measurement is time-tagged within $\pm J$ seconds with $J$ denoting the jitter bound. Fig.~\ref{fig:jitter_error} reports the AoD error against $J$, where the ranking inverts relative to the outage case on both axes. On elevation, at $J=\SI{5}{\second}$ the KF attains the lowest RMSE (\SI{0.199}{\degree}), followed by Trigger-LS (\SI{0.244}{\degree}), whereas Batch-LS and KalmanNet reach \SIrange{0.39}{0.41}{\degree}. The GRU performs worst, its RMSE (\SI{0.649}{\degree}) matching that of the raw measurement (\SI{0.654}{\degree}), because its design passes per-sample timing noise through rather than averaging it out. Azimuth shows the same ordering at larger magnitude (KF \SI{0.40}{\degree} vs.\ GRU \SI{1.72}{\degree}). Thus, the GRU prevails under outage by learning the motion model, while the model-based filters prevail under jittery updates by smoothing.

Finally, we drive an STK link-budget simulation for outage case to realize the effect of estimators in maintaining the link performance under control link degradation. We measure the resulting transmitter gain loss relative to truth pointing, i.e., $\Delta G = G_{\mathrm{truth}} - G_{\mathrm{est}}$ in \si{\dB}, during the \SI{50}{\second} outage as seen in Fig.~\ref{fig:lb_missing}. In the 1D case, the unfiltered beam drifts into a deep antenna null, incurring an average loss of \SI{12.2}{\dB} and a worst-case loss of \SI{57.5}{\dB}. By contrast, the classical filters and KalmanNet lose only \SIrange{0.6}{0.7}{\dB} (mean) and \SIrange{1.7}{2.0}{\dB} (worst), while the GRU holds the link within \SI{0.05}{\dB} (mean) and \SI{0.46}{\dB} (worst) of ideal pointing. In 2D case,  every estimator still far outperforms None, but the GRU now incurs the largest estimator loss (\SI{1.85}{\dB} mean, \SI{9.64}{\dB} worst) owing to its weaker azimuth holdover, while the filters remain near \SIrange{0.9}{1.1}{\dB}. Pointing accuracy thus dominates the link, and the learned estimator's advantage is confined to the elevation-limited (1D) regime.

\section{Conclusions}
\label{sec:conclusion}

In this paper, we proposed a DT framework that makes the transmit chain robust to control-link
degradation. Even when the uplink is delayed or lost, the DT keeps supplying an AoD
estimate and the beam stays on the ET. Across the evaluated degradation modes, different estimators dominate in different regimes. Every estimator except the plain KF re-acquires the beam from large initial offsets up to \SI{10}{\degree}. Under a sustained uplink loss in 1D case, the GRU exploits the orbital motion to extend the tolerable outage by roughly
\SI{20}{\second} over the model-based filters, while under timing jitter the smoothing filters are best and the learned estimator offers no benefit, since it passes per-sample noise through rather than averaging it out. In RF link, an unfiltered beam loses tens of decibels of transmit gain during a dropout, up to \SI{57.5}{\dB}, which effectively breaks the link. Whereas any of the estimators confines the loss to well under \SI{2}{\dB}, the learned estimator is near-ideal on the elevation axis but loses the advantage on the faster azimuth axis. These gains require only a lightweight, disruption-aware estimation layer and no change to the underlying beamforming pipeline. Future work includes combining the holdover capability of the learned estimator with the jitter rejection of the smoothing filters, extending the framework to multi-receiver tracking, and validating it against more detailed RF settings.

\begingroup
\footnotesize
\bibliographystyle{ieeetr}
\bibliography{cite}
\endgroup
\end{document}